\documentclass[12pt]{iopjournal}

\usepackage[T1]{fontenc}
\usepackage{amsmath}
\usepackage{mathptmx}
\usepackage[scaled=0.92]{helvet}
\usepackage{booktabs}
\usepackage[numbers,sort&compress,square]{natbib}
\usepackage{microtype}

\makeatletter
\fancyhfoffset[L]{0mm}
\renewcommand{\articletype}[1]{{\noindent\small\sffamily\bfseries\MakeUppercase{#1}\par}\vspace{4mm}}
\renewcommand{\affil}[1]{{\fontsize{10}{13}\selectfont\raggedright #1\par}}
\renewcommand{\email}[1]{\vspace{2mm}{\fontsize{10}{13}\selectfont\raggedright {\bfseries E-mail:} #1\par}\vspace{2mm}}
\renewcommand{\keywords}[1]{{\fontsize{10}{13}\selectfont\raggedright {\bfseries Keywords:} #1\par}}
\renewenvironment{abstract}{\par\vspace{5mm}{\color{gray}\hrule}\vspace{3mm}\noindent{\bfseries Abstract}\par\noindent\ignorespaces}
  {\par\vspace{3mm}{\color{gray}\hrule}}
\renewcommand{\@makecaption}[2]{\vskip\abovecaptionskip{\raggedright\fontsize{10}{12.5}\selectfont {\bfseries #1.} #2\par}\vskip\belowcaptionskip}
\renewcommand{\tabular}{\fontsize{10}{12.5}\selectfont\oldtabular}
\makeatother
\newcommand{\onecol}{0.60\textwidth}

\newcommand{\Enbi}{E_{\rm NBI}}
\newcommand{\Pnbi}{P_{\rm NBI}}
\newcommand{\rhon}{\rho_{\rm N}}
\newcommand{\wexb}{\omega_{E\times B}}

\usepackage{indentfirst}
\begin{document}

\articletype{Paper}

\title{Response of ion heating and transport to neutral beam energy at constant power in KSTAR FIRE mode}

\author{Jinyong Chung$^1$, S.J. Park$^{1,2}$, S.C. Hong$^2$, Janghyeok Lee$^1$, H. Han$^2$, Yong-Su Na$^{1,*}$ and the KSTAR Team$^2$}

\affil{$^1$Department of Nuclear Engineering, Seoul National University, Seoul, Republic of Korea}
\affil{$^2$Korea Institute of Fusion Energy, Daejeon, Republic of Korea}
\affil{$^*$Author to whom any correspondence should be addressed.}

\email{ysna@snu.ac.kr}


\begin{abstract}
Fast-ion-regulated enhancement (FIRE) mode in KSTAR sustains an ion internal transport barrier (ITB) with a large fraction of fast ions from neutral beam injection. To study how the ion temperature responds to the beam energy, the energy of two beam sources was varied between 58.5 and 78.2~keV at constant total power within one discharge. At high beam energy the ion temperature gradient inside the ITB became steeper, while the ion temperature outside the ITB foot became lower. The core ion temperature and the electron profiles changed little. Power balance analysis shows that the ion heat flux inside the ITB did not increase, which suggests that the steeper gradient resulted from lower ion heat transport and not from stronger heating. The $E\times B$ shearing rate was also higher in the inner part of the steep gradient. The lower ion temperature outside the ITB foot is consistent with the lower ion heating, and a change in transport may also have contributed. These results suggest that the beam energy at constant power can change the ion temperature profile through transport as well as through heating.
\end{abstract}

\section{Introduction}
\label{sec:intro}

Internal transport barriers (ITBs) provide a route to the high ion temperature required for a fusion reactor~\cite{koide1994}. In KSTAR, the fast-ion-regulated enhancement (FIRE) mode~\cite{han2022,na2026} sustains an ion ITB with a central ion temperature approaching 10~keV without ELMs or significant impurity accumulation. It is accessed with neutral beam injection (NBI) at moderate power into low-density diverted plasmas while avoiding the L--H transition~\cite{han2022,hanhs2024}. The fast ion density in the core is comparable to the thermal ion density~\cite{han2022,na2026}.

Fast ions can stabilise ion temperature gradient turbulence in several ways~\cite{tardini2007,citrin2013,disiena2018,hahm2023,na2025}. Gyrokinetic analyses of FIRE mode identified the dilution of the thermal ions as the dominant effect and found the $E\times B$ shear to be notable but not dominant~\cite{kimd2023,na2026}.

NBI supplies the fast ions of FIRE mode and is also its main source of ion heating and torque. The beam energy $\Enbi$ affects all of these even when the beam power $\Pnbi$ is constant. It changes the beam deposition and the partition of the power between ions and electrons~\cite{stix1972}. Control of the beam energy at constant power has been developed on several tokamaks~\cite{pace2017,scoville2019,boyer2019,hopf2024}. In ASDEX Upgrade, two discharges with the same beam power were compared and the lower beam energy gave the higher ion temperature~\cite{hopf2024}. This was in line with the calculated ion heating, but possible differences in transport remained to be assessed.

In KSTAR, the Advanced NBI Control~\cite{hong2024} allows the energy and power of the NBI-2 sources to be controlled independently within a discharge. It has been applied to FIRE mode to study its operational window and MHD stability~\cite{hong2024,hong2025fec}. In this paper it is used to vary $\Enbi$ at constant $\Pnbi$ in a single FIRE mode discharge. The aim is to determine whether the change in ion heating explains the response of the ion temperature or whether the ion heat transport changed as well.

Section~\ref{sec:setup} describes the experiment and section~\ref{sec:analysis} the analysis. The results are presented in section~\ref{sec:results} and discussed in section~\ref{sec:discussion}. Section~\ref{sec:conclusion} gives the conclusions.

\section{Experimental setup}
\label{sec:setup}

\subsection{Advanced NBI Control}
\label{sec:anbi}

In conventional operation, the beam energy and power of each KSTAR NBI source~\cite{kimts2014} are set together before the discharge and held fixed. The Advanced NBI Control can vary them during the discharge~\cite{hong2024}. In the constant-power mode used here, $\Enbi$ is changed through the voltage of the first grid and the arc power is adjusted to keep $\Pnbi$ fixed~\cite{hong2024}. The energy was changed in steps of $\approx1$~keV every 0.1--0.15~s, so that it varied almost linearly in time.

\subsection{FIRE mode shot 39229}
\label{sec:shot}

\begin{figure}[!tbp]
\centering
\includegraphics[width=0.55\textwidth]{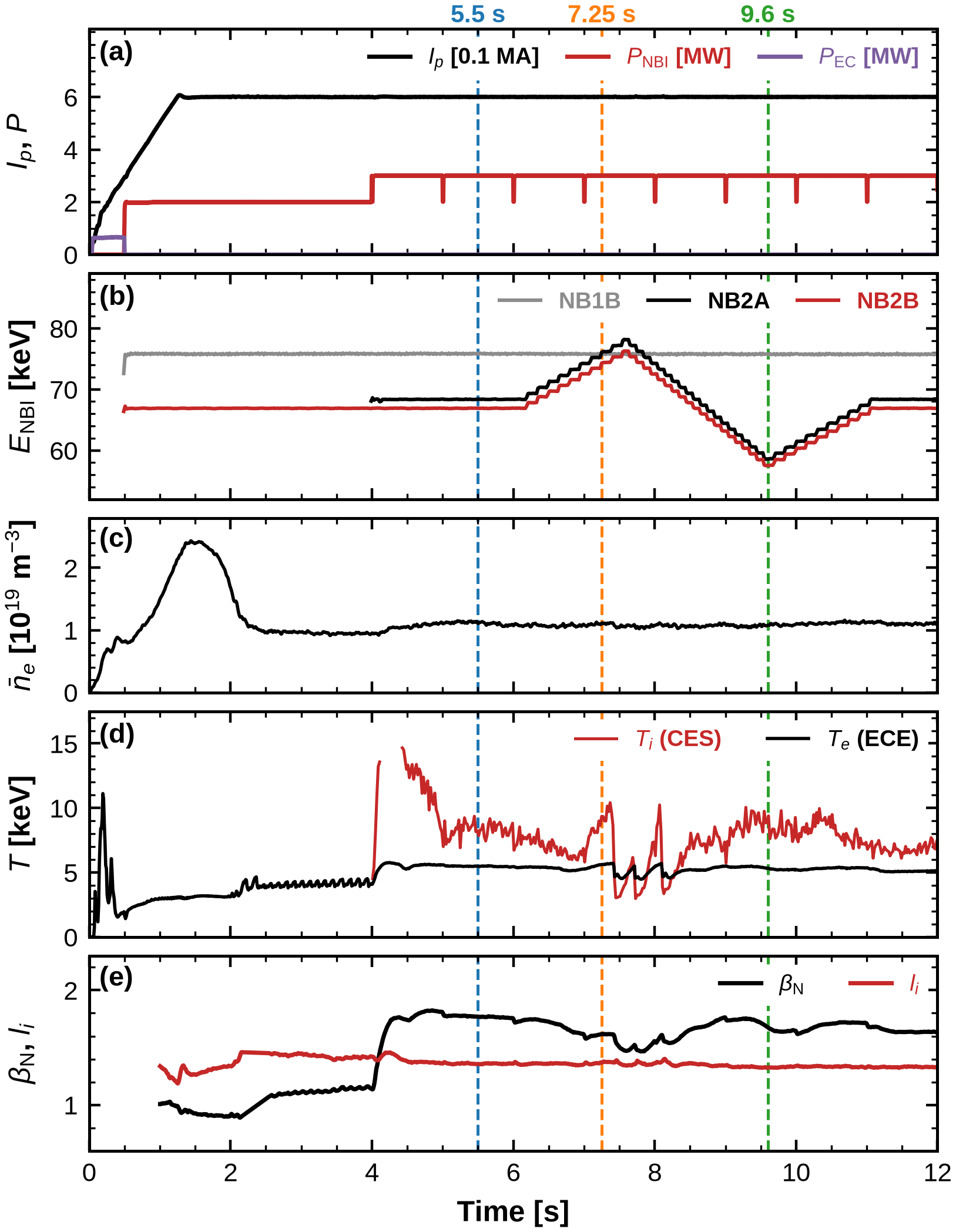}
\caption{Overview of KSTAR FIRE mode shot 39229. (a) Plasma current $I_p$, NBI power $\Pnbi$ and EC power $P_{\rm EC}$. (b) Beam energies of NB1B, NB2A and NB2B. (c) Line-averaged electron density. (d) Electron temperature from ECE and ion temperature from the innermost CES channel. (e) Normalised beta $\beta_N$ and internal inductance $l_i$ from EFIT. The vertical dashed lines mark the three analysis times. The short notches in $\Pnbi$ are interruptions of NB1B for the CES background subtraction.}
\label{fig:overview}
\end{figure}

Shot 39229 was selected from a series of FIRE mode discharges with the constant-power mode because it has periods without sawtooth crashes at both high and low $\Enbi$ and profile measurements over the whole variation. Figure~\ref{fig:overview} shows its time evolution. The toroidal field was 1.9~T, the plasma current $\approx0.6$~MA and $q_{95}\approx4.2$. The plasma was heated by three beam sources with a total power of $\approx3$~MW from 4~s. The central ion temperature was 8--10~keV.

Source NB1B was kept at $\approx76$~keV. The energies of NB2A and NB2B were ramped together from $\approx6$~s, each at a constant power of 1.0~MW. The energy of NB2A rose from 68.4~keV to 78.2~keV at 7.57~s, fell to 58.5~keV at 9.56~s and then returned to its initial value. That of NB2B followed 1--2~keV lower. All sources inject in the co-current direction~\cite{hong2024,na2026}. NB2B is directed upward by $5.5^\circ$ with a tangency radius of 1.56~m for off-axis injection~\cite{jung2017,nab2022}.

In the following, $\Enbi$ denotes the beam energy of NB2A. Profiles are compared at 5.5~s (68.4~keV), 7.25~s (76.2~keV) and 9.6~s (58.6~keV). The time of 7.25~s was chosen instead of the energy maximum because sawtooth crashes occurred around the maximum. Table~\ref{tab:params} lists the main parameters.

\begin{table}[!tbp]
\caption{\label{tab:params}Main parameters of shot 39229 at the three analysis times. The central values are from the fitted profiles.}
\centering
\begin{tabular}{@{}llll}
\toprule
 & 5.5~s & 7.25~s & 9.6~s\\
\midrule
$\Enbi$ of NB2A / NB2B [keV] & 68.4 / 66.9 & 76.2 / 74.4 & 58.6 / 57.5\\
$\bar n_e$ [$10^{19}$~m$^{-3}$] & 1.13 & 1.10 & 1.08\\
$n_{e,0}$ [$10^{19}$~m$^{-3}$] & 1.89 & 1.94 & 2.04\\
$T_{e,0}$ [keV] & 3.1 & 3.2 & 3.0\\
$T_{i,0}$ [keV] & 8.8 & 9.2 & 8.6\\
$\beta_N$ & 1.77 & 1.61 & 1.68\\
Stored energy $W_{\rm MHD}$ [kJ] & 320 & 290 & 304\\
\bottomrule
\end{tabular}
\end{table}

\subsection{MHD activity}
\label{sec:mhd}

\begin{figure}[!tbp]
\centering
\includegraphics[width=\textwidth]{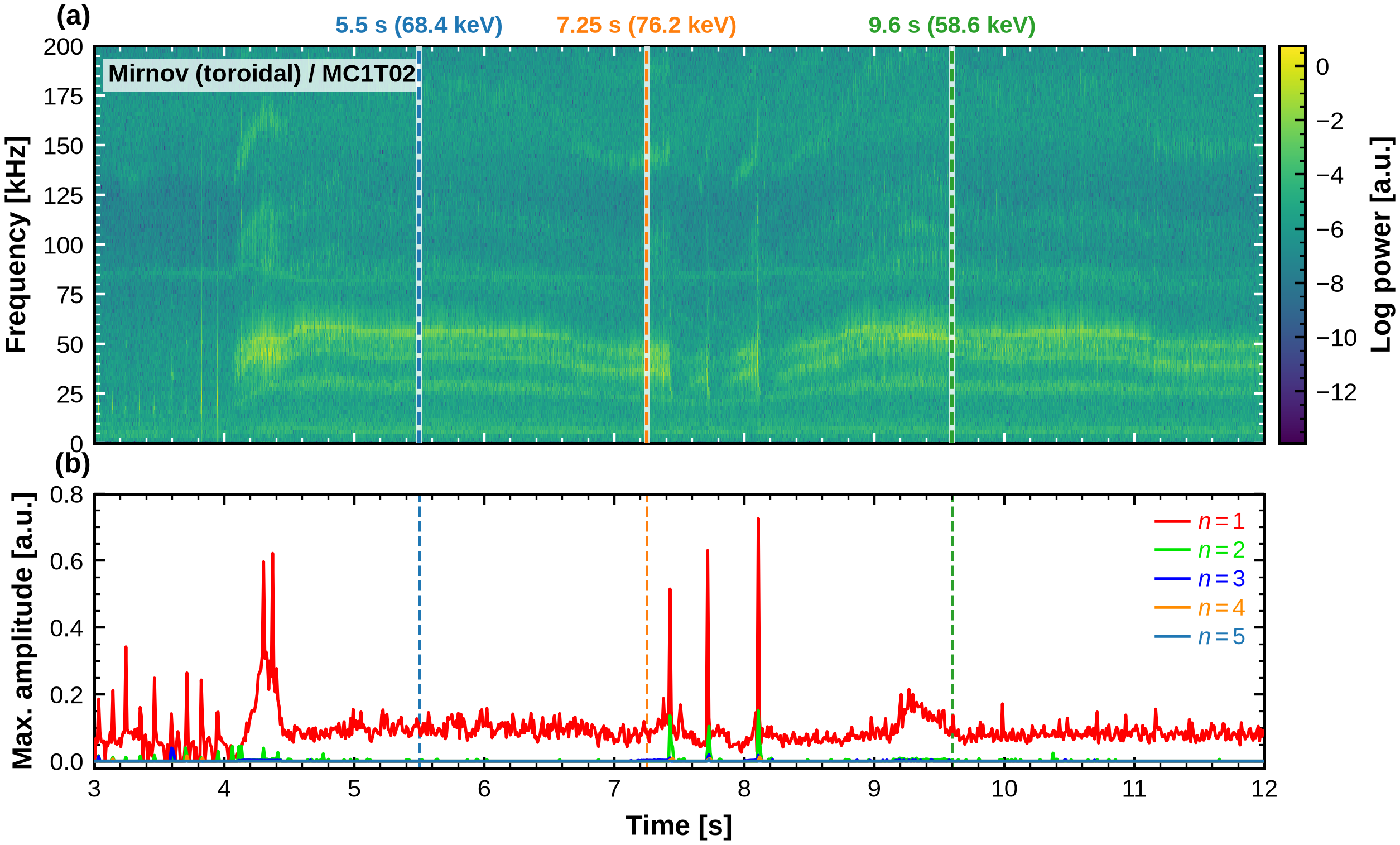}
\caption{Magnetic fluctuations in shot 39229. (a) Spectrogram of a toroidal Mirnov coil. (b) Maximum amplitudes of the toroidal mode numbers $n=1$--5. The vertical dashed lines mark the three analysis times.}
\label{fig:mhd}
\end{figure}

Figure~\ref{fig:mhd} shows the Mirnov spectrogram and the toroidal mode amplitudes obtained with the analysis platform PRISM~\cite{leejk2026}. An $n=1$ mode was present throughout the variation of $\Enbi$ and its amplitude was similar at the three analysis times. Sawtooth crashes occurred at 7.43, 7.72 and 8.11~s, close to the maximum of $\Enbi$, and the three analysis times lie outside this period.

A coherent line at 142--146~kHz appeared at $\approx6.8$~s and was strongest shortly before the first sawtooth crash. The strongly chirping Alfv\'enic modes near 200~kHz seen in other FIRE mode discharges~\cite{na2026} were not found.

\section{Analysis methods}
\label{sec:analysis}

\subsection{Interpretative integrated modelling}
\label{sec:workflow}

The discharge was analysed with the integrated modelling suite TRIASSIC~\cite{leecy2021}. The electron density and temperature were measured by Thomson scattering~\cite{leejh2014} and the ion temperature and toroidal rotation by charge-exchange spectroscopy (CES) of carbon~\cite{ko2014}. The profiles were mapped onto EFIT equilibria~\cite{lao1985} and fitted. The carbon and main ion temperatures were assumed to be equal. $Z_{\rm eff}$ was set to 2.0 with carbon as the only impurity, similar to earlier FIRE mode analyses~\cite{han2022,kimd2023,na2026}.

NUBEAM~\cite{pankin2004} calculates the fast ion density, the beam heating and the torque, and ASTRA~\cite{pereverzev2002} performs the power balance analysis. The calculation covers the whole variation of $\Enbi$ continuously. It uses the measured beam energies and profiles fitted at 13 times between 5 and 12~s with linear interpolation in between. The profiles shown below are averages over $\pm0.1$~s. The radial coordinate $\rhon$ is the square root of the normalised toroidal flux.

\subsection{Fast ion content}
\label{sec:neutron_method}

In the reference analysis the fast ion diffusivity $D_{\rm f}$ in NUBEAM was set to zero. This assumption was tested with the measured neutron emission rate, as was done for an earlier FIRE mode discharge~\cite{na2026}. Almost all neutrons came from reactions that involve beam ions, so that the rate reflects the fast ion content. The measured and calculated rates are compared relative to their values at 5.5~s. To test the sensitivity of the results to the fast ion content, the analysis was repeated with a uniform $D_{\rm f}$ during 6.6--8.4~s. A value of 0.043~m$^2$~s$^{-1}$ reproduces the measured rate at 7.25~s. A larger value of 0.10~m$^2$~s$^{-1}$ was also used.

\subsection{Ion heat diffusivity and $E\times B$ shearing rate}
\label{sec:pba}

The ion heat flux $q_i$ follows from the power balance of the thermal ions, which includes the beam heating, the energy exchange with the electrons and the time derivative of the thermal energy. The ion heat diffusivity is
\begin{equation}
\chi_i=-\frac{q_i}{n_i\,\nabla T_i} ,
\label{eq:chi}
\end{equation}
where $n_i$ is the thermal ion density. Convection is not separated from conduction.

The $E\times B$ shearing rate is~\cite{waltzmiller1999}
\begin{equation}
\wexb=-\frac{r}{q}\frac{\partial}{\partial r}\left(\frac{E_r}{RB_\theta}\right) .
\label{eq:wexb}
\end{equation}
The radial electric field $E_r$ was evaluated from the measured toroidal rotation of carbon. The diamagnetic and poloidal rotation terms of the radial force balance are not included because the poloidal rotation was not measured. Their effect is described in section~\ref{sec:mechanisms}.

\section{Results}
\label{sec:results}

\subsection{Ion temperature response}
\label{sec:ti}

\begin{figure}[!tbp]
\centering
\includegraphics[width=0.72\textwidth]{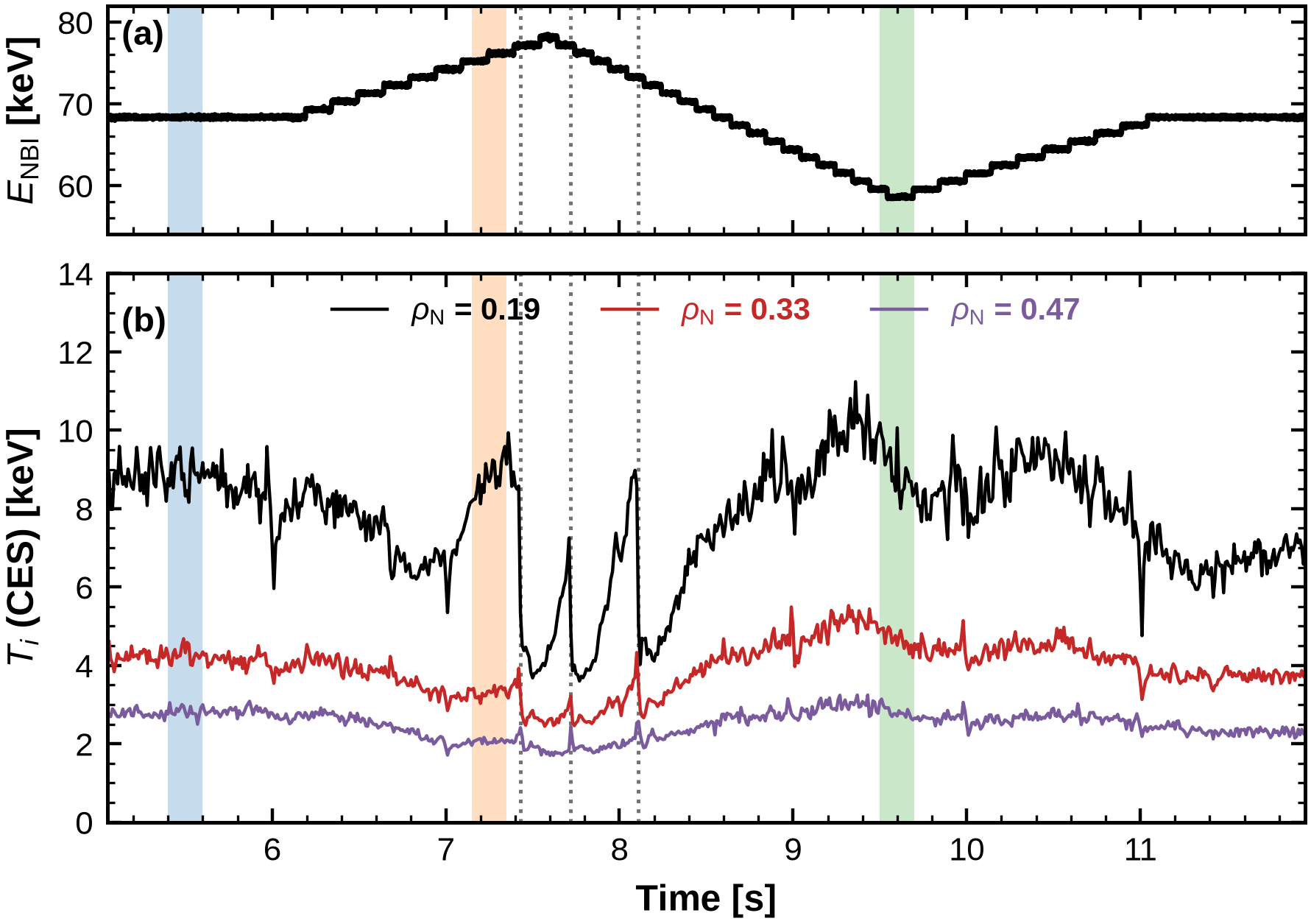}
\caption{Ion temperature during the variation of $\Enbi$ in shot 39229. (a) Beam energy of NB2A. (b) $T_i$ measured by CES at three radii. The coloured bands mark the three analysis times and the dotted lines the sawtooth crashes.}
\label{fig:titime}
\end{figure}

Figure~\ref{fig:titime} shows the ion temperature $T_i$ measured by CES during the variation of $\Enbi$. At $\rhon\approx0.33$ and 0.47, $T_i$ decreased while $\Enbi$ rose and increased while $\Enbi$ fell. Since $T_i$ responded to both the rise and the fall of $\Enbi$, a slow drift of the discharge is an unlikely explanation. After $\Enbi$ had returned to its initial value, $T_i$ remained lower than before the variation.

\begin{figure}[!tbp]
\centering
\includegraphics[width=\onecol]{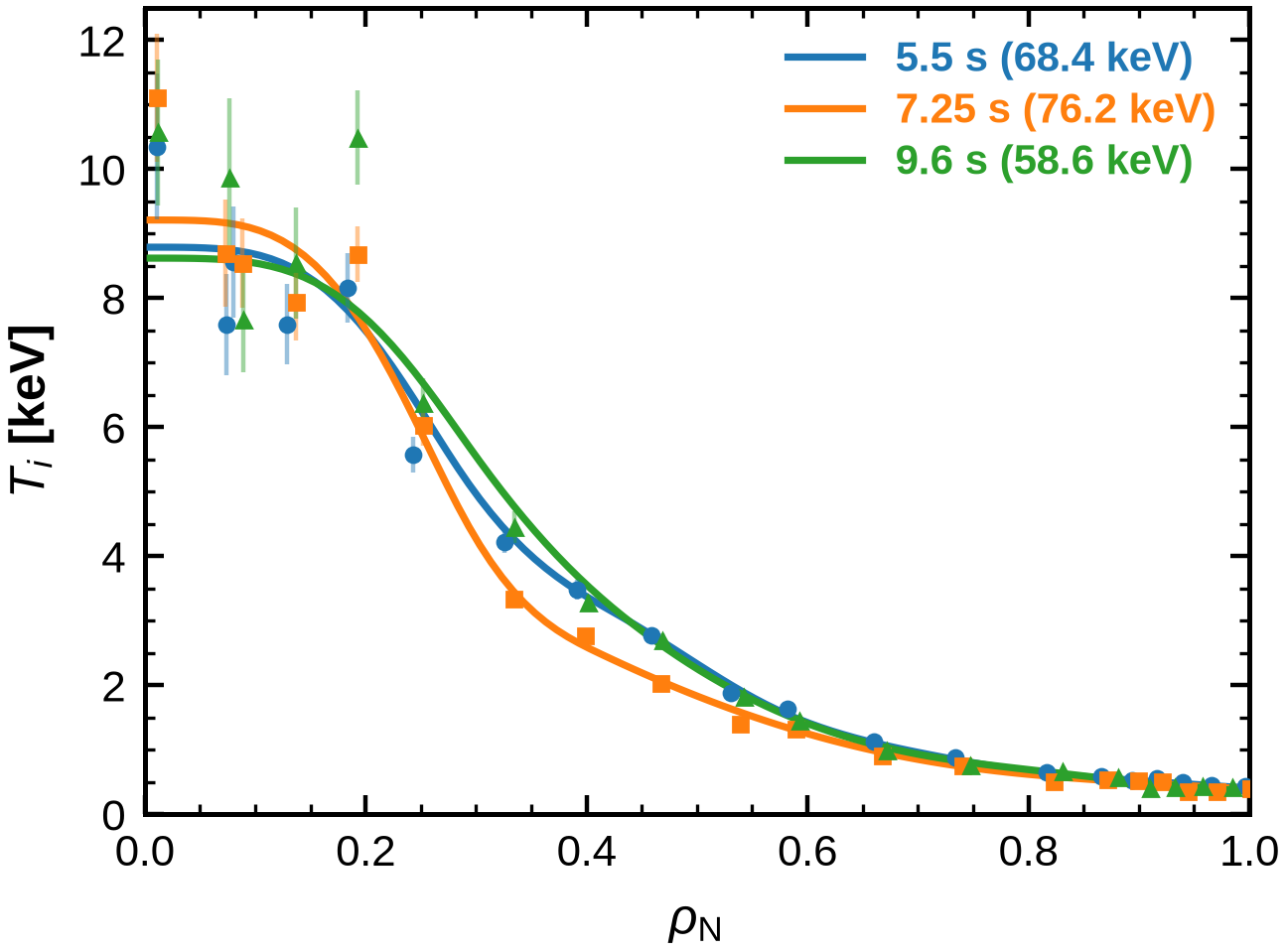}
\caption{Ion temperature profiles of shot 39229 from CES (symbols) and fits (lines) at the three analysis times.}
\label{fig:ti}
\end{figure}

The $T_i$ profiles at the three analysis times are compared in figure~\ref{fig:ti}. Two regions behaved differently at 7.25~s, when $\Enbi$ was highest. Inside the ITB, over $\rhon\approx0.2$--0.3, the gradient was steeper than at the other two times. Outside the ITB foot, over $\rhon\approx0.4$--0.6, $T_i$ was lower by up to 27\%. The two changes offset each other, and the core $T_i$ was nearly the same at the three times.

\begin{figure}[!tbp]
\centering
\includegraphics[width=\textwidth]{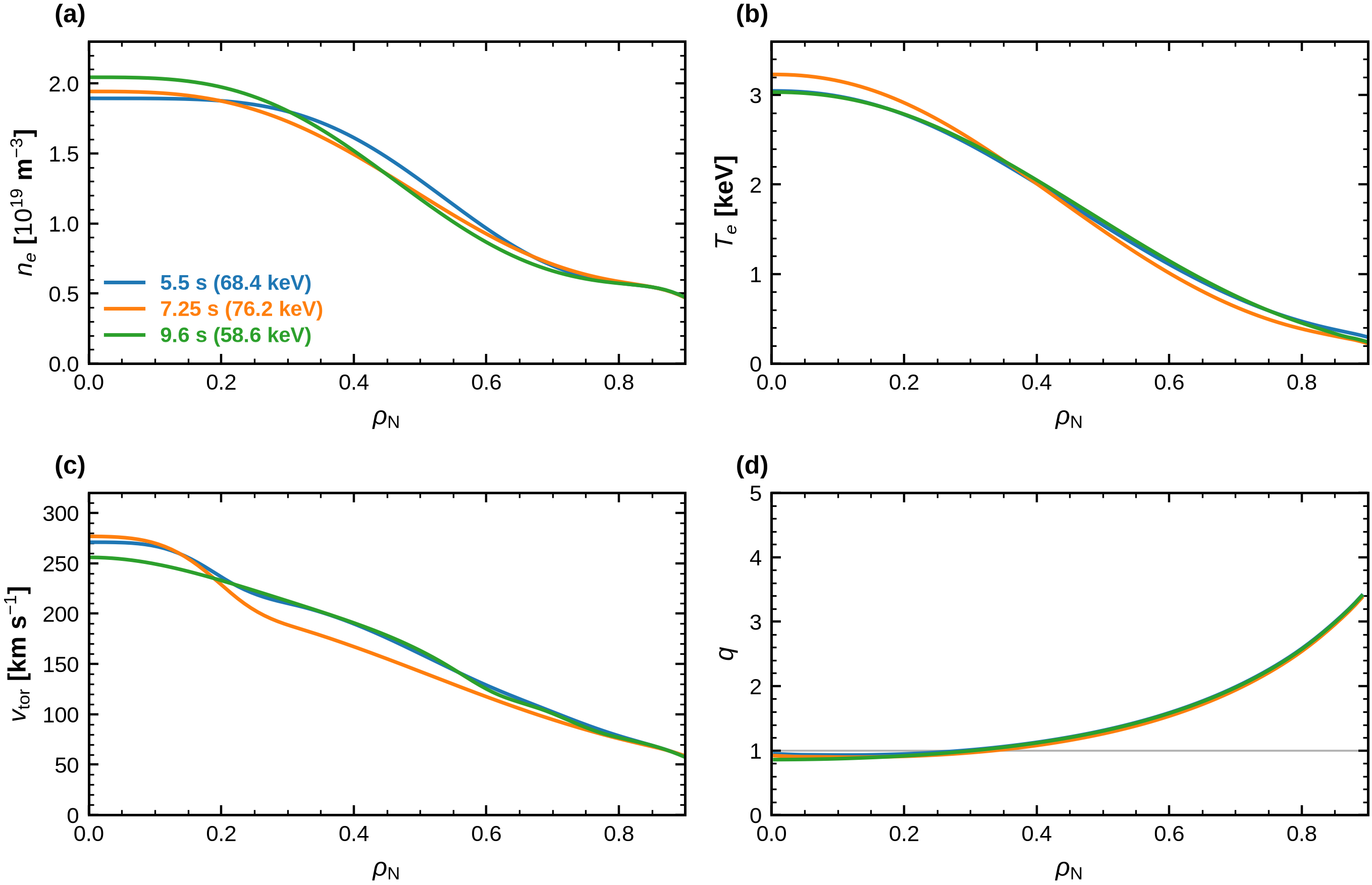}
\caption{Profiles of shot 39229 at the three analysis times. (a) Electron density and (b) electron temperature from fits to the Thomson scattering data. (c) Toroidal rotation of carbon from fits to the CES data. (d) Safety factor from the TRIASSIC analysis.}
\label{fig:kinetic}
\end{figure}

The electron density, electron temperature and $q$ profiles changed much less (figure~\ref{fig:kinetic}). The differences in $T_i$ are thus unlikely to result from changes in these profiles. The toroidal rotation showed the same behaviour as $T_i$, with a steeper gradient inside the ITB and a lower value further out.

\subsection{Beam heating and fast ion content}
\label{sec:heating}

\begin{figure}[!tbp]
\centering
\includegraphics[width=\textwidth]{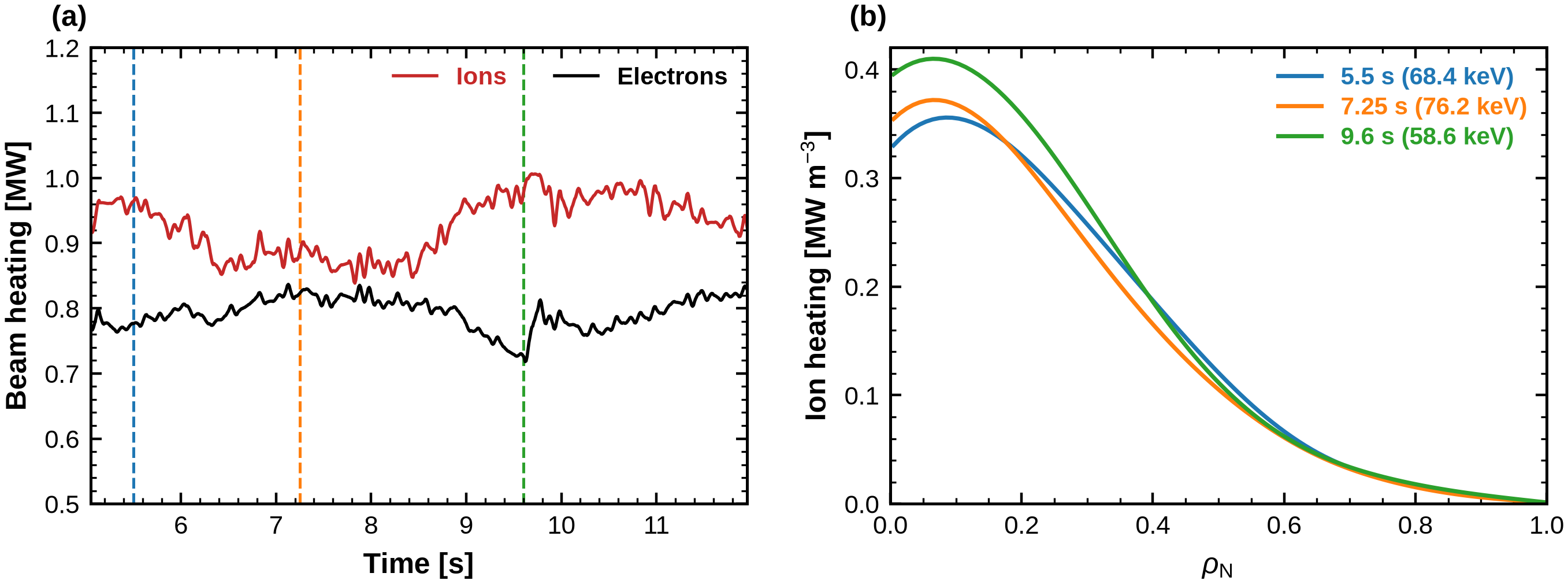}
\caption{Beam heating in shot 39229 calculated by NUBEAM with $D_{\rm f}=0$. (a) Total heating of the thermal ions and electrons. The vertical dashed lines mark the three analysis times. (b) Profiles of the ion heating power density.}
\label{fig:heating}
\end{figure}

Figure~\ref{fig:heating} shows the calculated beam heating. When $\Enbi$ increased, the heating shifted from the ions to the electrons, as expected from the slowing down of beam ions~\cite{stix1972}. The ion heating power was 7--10\% lower at 7.25~s than at the other two times (table~\ref{tab:key}). The lower heating is consistent with the lower $T_i$ outside the ITB foot, but it cannot explain the steeper gradient inside the ITB.

\begin{figure}[!tbp]
\centering
\includegraphics[width=\onecol]{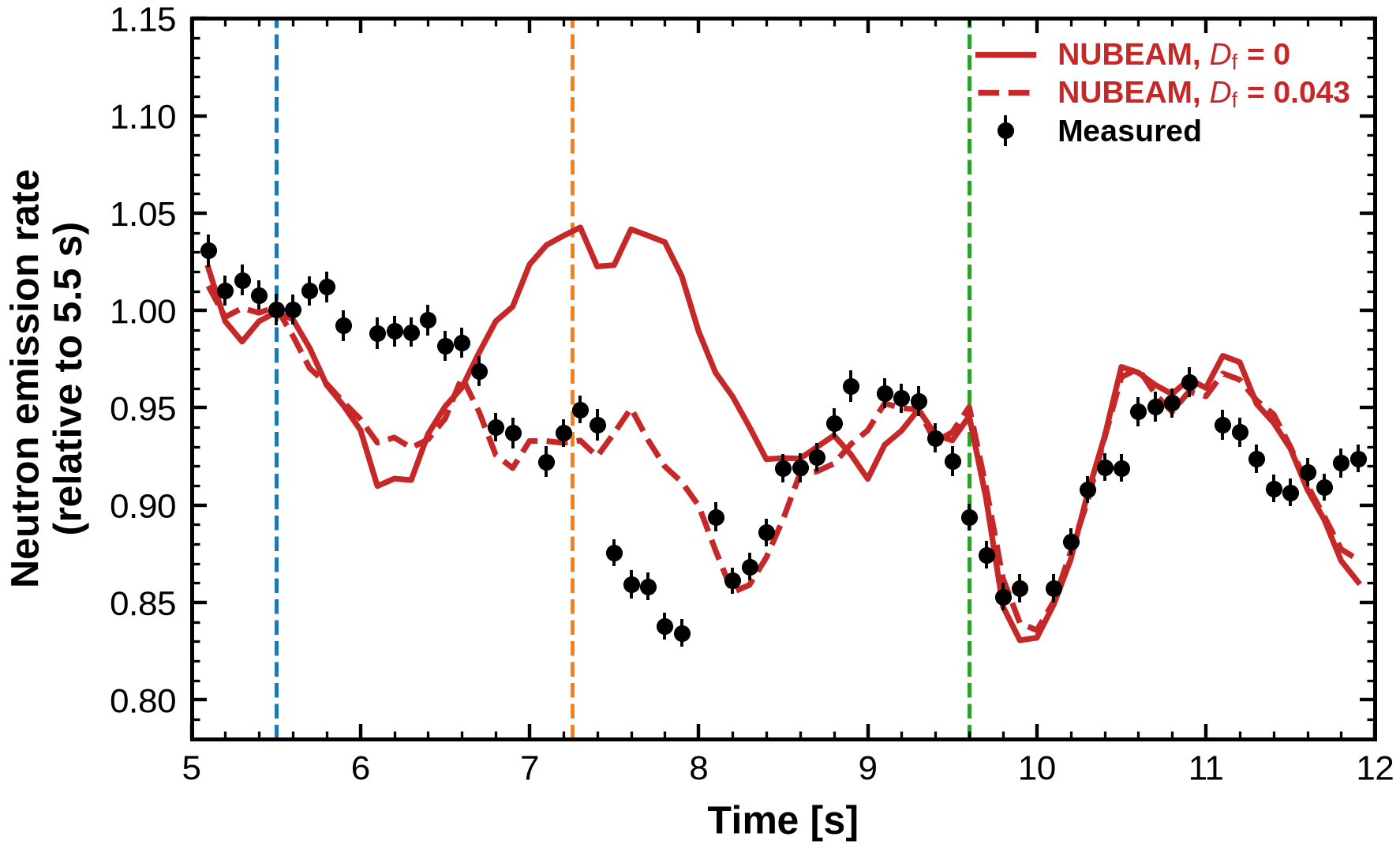}
\caption{Neutron emission rate of shot 39229 relative to its value at 5.5~s, measured (symbols) and calculated by NUBEAM with $D_{\rm f}=0$ (solid) and with $D_{\rm f}=0.043$~m$^2$~s$^{-1}$ during 6.6--8.4~s (dashed). The vertical dashed lines mark the three analysis times.}
\label{fig:neutron}
\end{figure}

The measured neutron emission rate is compared with the calculation in figure~\ref{fig:neutron}. Around 7.25~s the calculated rate with $D_{\rm f}=0$ was $\approx10\%$ higher than the measured one, which indicates that the plasma contained fewer fast ions than calculated. The stored energy from EFIT supports this interpretation, since it decreased between 5.5 and 7.25~s by more than the calculated energy did. The difference in the neutron emission rate appeared at $\approx6.8$~s, at about the same time as the 142--146~kHz line (section~\ref{sec:mhd}). The first sawtooth crash came later and therefore cannot be its cause.

Around 6.2~s the measured and calculated rates agreed within 8\%. The value $D_{\rm f}=0.043$~m$^2$~s$^{-1}$ is therefore used as a sensitivity test, which shows how the results change when the fast ion content at 7.25~s is lower.

\begin{table}[!tbp]
\caption{\label{tab:key}Results of the power balance analysis at the three analysis times. At 7.25~s, values are given for two fast ion diffusivities $D_{\rm f}$ in m$^2$~s$^{-1}$. The profile quantities are averages over the stated region.}
\centering
\begin{tabular}{@{}lcccc@{}}
\toprule
 & 5.5~s & \multicolumn{2}{c}{7.25~s} & 9.6~s\\
 & & $D_{\rm f}=0$ & $D_{\rm f}=0.043$ & \\
\midrule
Beam heating of ions / electrons [MW] & 0.96 / 0.77 & 0.89 / 0.82 & 0.85 / 0.86 & 0.99 / 0.74\\
Beam torque [N~m] & 2.7 & 2.5 & 2.5 & 2.8\\
\midrule
\multicolumn{5}{@{}l}{\textit{Inside the ITB} ($\rhon=0.2$--0.3)}\\
Ion heat flux [kW~m$^{-2}$] & 20.5 & 20.7 & 19.0 & 22.8\\
$\chi_i$ [m$^2$~s$^{-1}$] & 0.33 & 0.29 & 0.23 & 0.41\\
$n_{\rm fast}/n_e$ & 0.36 & 0.39 & 0.32 & 0.34\\
$\wexb$ [$10^4$~s$^{-1}$] & 4.1 & \multicolumn{2}{c}{6.1} & 3.5\\
\midrule
\multicolumn{5}{@{}l}{\textit{Outside the ITB foot} ($\rhon=0.4$--0.6)}\\
Ion heat flux [kW~m$^{-2}$] & 29.0 & 28.2 & 25.7 & 30.5\\
$\chi_i$ [m$^2$~s$^{-1}$] & 1.6 & 2.5 & 2.2 & 2.0\\
$n_{\rm fast}/n_e$ & 0.31 & 0.34 & 0.31 & 0.37\\
\bottomrule
\end{tabular}
\end{table}

\subsection{Ion heat transport}
\label{sec:transport}

\begin{figure}[!tbp]
\centering
\includegraphics[width=\textwidth]{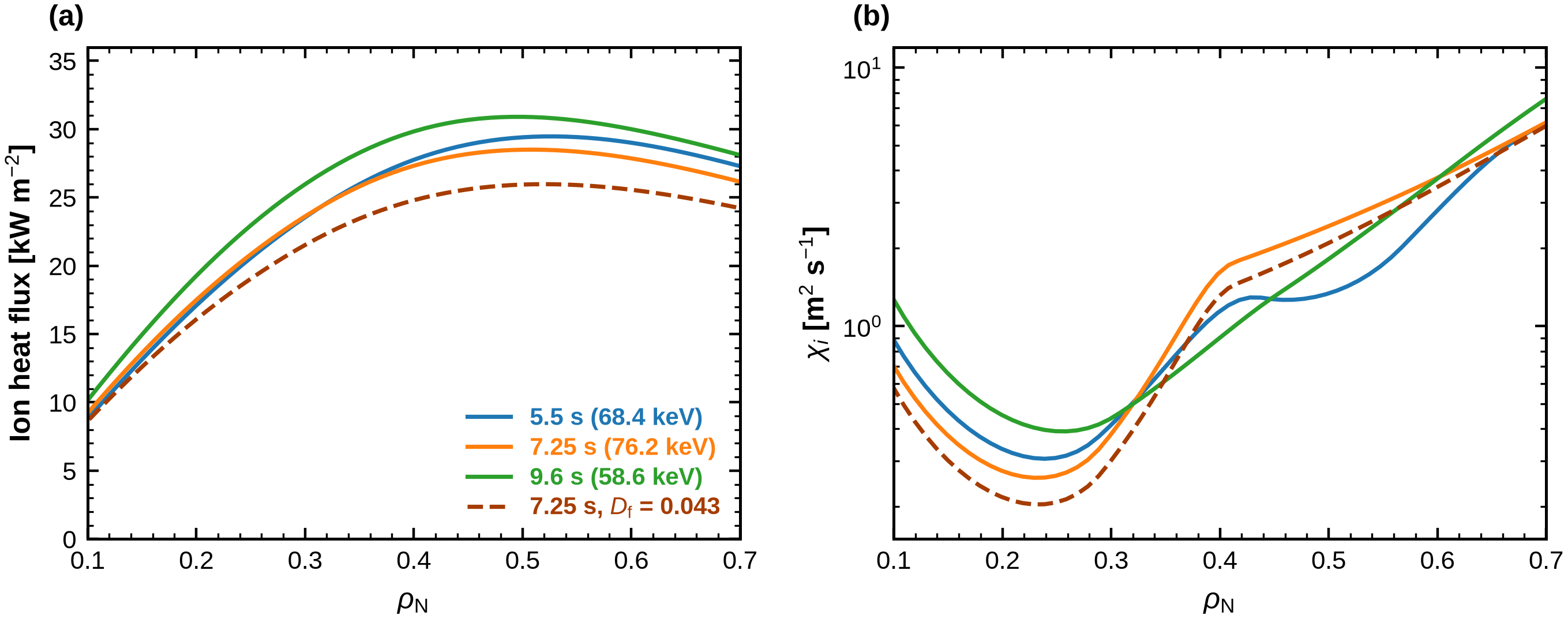}
\caption{(a) Ion heat flux and (b) ion heat diffusivity $\chi_i$ of shot 39229 from the power balance analysis with $D_{\rm f}=0$ (solid) and, at 7.25~s, with $D_{\rm f}=0.043$~m$^2$~s$^{-1}$ (dashed).}
\label{fig:transport}
\end{figure}

Figure~\ref{fig:transport} shows the ion heat flux and the ion heat diffusivity. Inside the ITB the heat flux at 7.25~s was similar to that at 5.5~s and lower than that at 9.6~s, although the $T_i$ gradient was the steepest. The ion heat diffusivity was therefore lowest at 7.25~s. A lower fast ion content at 7.25~s reduces the heat flux and lowers $\chi_i$ further. The conclusion that the ion heat transport decreased inside the ITB thus holds for all values of $D_{\rm f}$ considered. It is also supported by the CES data without profile fits. The ratio of the heat flux to the $T_i$ difference between $\rhon\approx0.19$ and 0.33 was lowest at 7.25~s.

The rotation gradient inside the ITB was also steepest at 7.25~s, although the beam torque was the lowest. This suggests that the momentum transport decreased together with the ion heat transport.

Outside the ITB foot, both the heating and the transport may have contributed to the lower $T_i$. With $D_{\rm f}=0$ the heat flux at 7.25~s was only slightly lower than at the other two times and $\chi_i$ was higher. With a lower fast ion content the heat flux decreases and a larger part of the temperature decrease can be explained by the heating.

\subsection{$E\times B$ shear and dilution}
\label{sec:mechanisms}

\begin{figure}[!tbp]
\centering
\includegraphics[width=\textwidth]{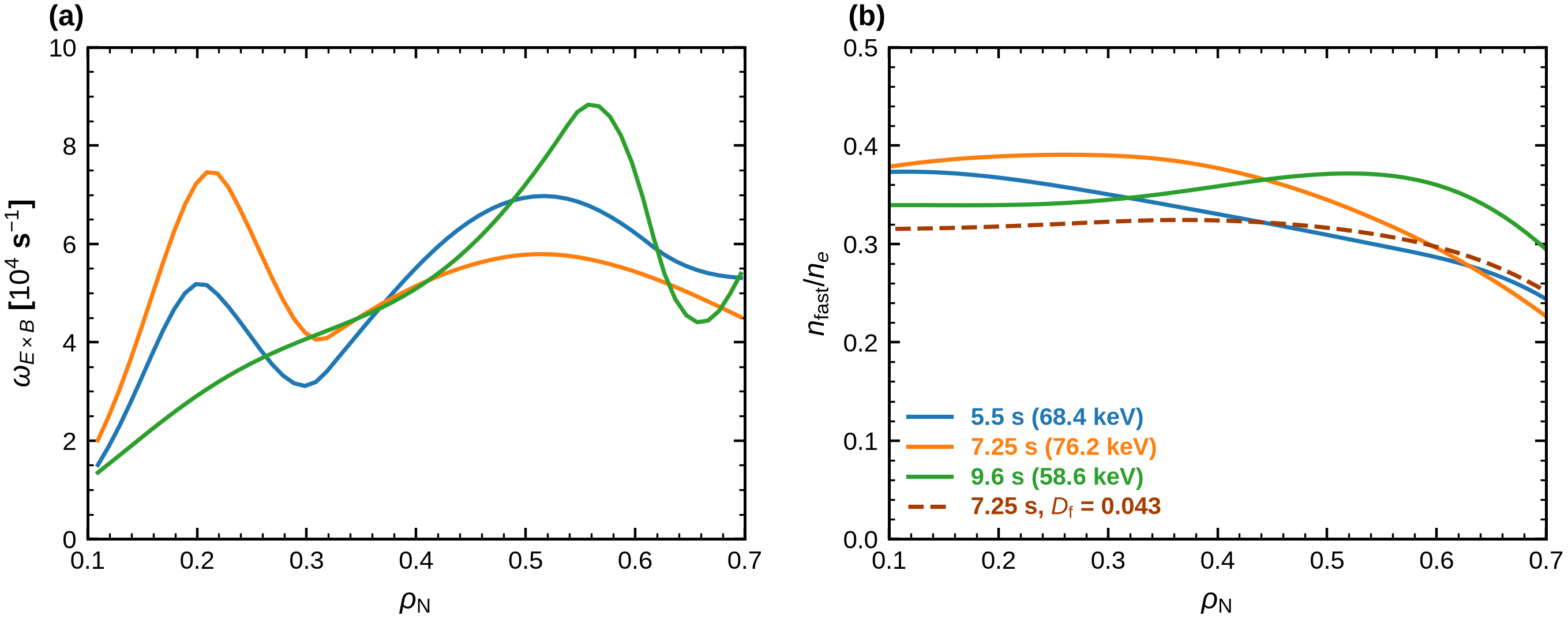}
\caption{(a) $E\times B$ shearing rate from the toroidal rotation and (b) fast ion density fraction $n_{\rm fast}/n_e$ from NUBEAM at the three analysis times of shot 39229 with $D_{\rm f}=0$ (solid) and, at 7.25~s, with $D_{\rm f}=0.043$~m$^2$~s$^{-1}$ (dashed).}
\label{fig:exbfast}
\end{figure}

Figure~\ref{fig:exbfast} shows the $E\times B$ shearing rate and the fast ion density fraction, which are related to the two stabilising effects considered for FIRE mode~\cite{kimd2023,na2026}. The shearing rate peaked near $\rhon\approx0.2$, and the peak was highest at 7.25~s. This is the region where $\chi_i$ was low. When the diamagnetic term and a calculated poloidal rotation term were added, the shearing rate near $\rhon\approx0.2$ was still highest at 7.25~s. Near $\rhon\approx0.3$ the added terms were as large as the rotation term and had the opposite sign, so that the shearing rate at 7.25~s was no longer the highest. Low transport and high $E\times B$ shear thus coincide around $\rhon\approx0.2$. The maximum near $\rhon\approx0.56$ at 9.6~s is sensitive to the fit of the rotation profile.

The fast ion density fraction was 0.3--0.4 at all three times, similar to earlier FIRE mode discharges~\cite{han2022,na2026}. Inside the ITB at 7.25~s it was highest with $D_{\rm f}=0$ and lowest with $D_{\rm f}=0.043$~m$^2$~s$^{-1}$. Whether a change in dilution contributed to the lower transport therefore depends on the fast ion content and is left open here.

\section{Discussion}
\label{sec:discussion}

\subsection{Transport inside the ITB}
\label{sec:disc_itb}

The steeper $T_i$ gradient at high $\Enbi$ points to lower ion heat transport, since the ion heat flux did not increase. The higher $E\times B$ shear near $\rhon\approx0.2$ is consistent with this change. A reduction of core transport by $E\times B$ shear has been reported for hot ion regimes in other devices~\cite{ernst1998,burrell1997}. The shear may, however, be a consequence as well as a cause. At constant power a higher beam energy gives a lower torque, so that the stronger shear must have resulted from a steeper rotation profile and thus from lower momentum transport. A reduction of transport and the $E\times B$ shear can reinforce each other, as known from other ITBs~\cite{burrell1997}.

Earlier studies of FIRE mode found dilution to be more important than $E\times B$ shear for the stabilisation of turbulence~\cite{kimd2023,na2026}. The present results address a different question, namely what changed between beam energies within one discharge.

\subsection{Ion temperature outside the ITB foot}
\label{sec:disc_outer}

The lower $T_i$ outside the ITB foot is in the direction expected from the lower ion heating at high $\Enbi$. The same trend was observed in ASDEX Upgrade~\cite{hopf2024}. With $D_{\rm f}=0$, however, the heat flux decreased much less than $T_i$, which suggests that transport increased as well. This increase becomes smaller when the fast ion content at 7.25~s is lower.

\subsection{Sawtooth activity}
\label{sec:disc_sawtooth}

The sawtooth crashes followed the steepening of the $T_i$ profile. Before the first crash, $T_i$ at $\rhon\approx0.19$ rose while it stayed low further out (figure~\ref{fig:titime}). At $\approx9.4$~s the core $T_i$ was at least as high, but $T_i$ further out was also high and no crashes occurred. The crashes therefore appear to be related to the steep gradient and not to a high core temperature alone. The steep gradient lay inside the $q=1$ surface, where a higher pressure destabilises the internal kink mode~\cite{porcelli1996,chapman2007}. Fast ions can stabilise sawtooth activity~\cite{graves2004,chapman2007}, so that the lower fast ion content indicated by the neutron emission rate may also have played a role.

\subsection{Future work}
\label{sec:future}

Further discharges with a sustained high $\Enbi$ without sawtooth crashes would separate the response to $\Enbi$ from the plasma state just before the crashes. They would also show whether the response is the same under the tungsten wall conditions of KSTAR. The cause of the lower neutron emission rate at high $\Enbi$ and its possible relation to the 142--146~kHz line need to be studied. Predictive simulations with a turbulent transport model and nonlinear gyrokinetic simulations will be needed to separate the roles of $E\times B$ shear and dilution.

\section{Conclusion}
\label{sec:conclusion}

The energy of two of the three beam sources was varied at constant total beam power within one KSTAR FIRE mode discharge with the Advanced NBI Control. At high beam energy the ion temperature gradient inside the ITB became steeper and the ion temperature outside the ITB foot became lower. The core ion temperature and the electron profiles changed little.

The steeper gradient inside the ITB is attributed to lower ion heat transport, because the ion heat flux did not increase. This result holds for all fast ion diffusivities considered. The $E\times B$ shear was stronger in the inner part of the steep gradient and may have contributed to the lower transport. The role of dilution can be assessed once the fast ion content at high beam energy is better constrained.

The lower ion temperature outside the ITB foot can be explained partly by the lower ion heating. An increase in transport may also have contributed.

Varying the beam energy at constant power thus changed the ion temperature profile through transport as well as through heating. Sawtooth crashes appeared after the gradient had steepened near the maximum beam energy. This should be considered when the beam energy is used to control the ITB in FIRE mode.

\ack{The authors thank the KSTAR team for the operation of the device and the diagnostics.}

\funding{This research was supported by the National Research Foundation of Korea (NRF) funded by the Korean government (MSIT) (No.\ RS-2026-25545529 and No.\ RS-2026-25547875).}

\data{The data that support the findings of this study are available from the corresponding author upon reasonable request.}

\bibliographystyle{iopart-num}
\bibliography{refs}

\end{document}